\documentclass[]{interact}

\usepackage[T1]{fontenc}
\usepackage{lmodern} 
\usepackage[utf8]{inputenc} 
\usepackage{graphicx}
\usepackage{xcolor}
\usepackage{placeins}
\usepackage{physics}
\usepackage{enumitem}
\usepackage{amsmath}
\usepackage{mathrsfs}
\usepackage{amssymb,mathtools}
\usepackage{amsthm}

\usepackage[
backend=biber,
style=alphabetic,
]{biblatex}
\newtheorem{theorem}{Theorem}[section]
\newtheorem{lemma}[theorem]{Lemma}
\newtheorem{proposition}[theorem]{Proposition}
\theoremstyle{definition}
\newtheorem{definition}[theorem]{Definition}
\theoremstyle{remark}
\newtheorem{remark}[theorem]{Remark}

\newcommand{\Laplace}{\mathcal{L}}
\newcommand{\der}{\mathrm{d}}
\newcommand{\besk}{\mathrm{K}}

\newcommand{\dip}{\mathcal{A}}
\newcommand{\Mspace}{\mathcal{M}}

\newcommand{\R}{\mathbb{R}}

\newcommand{\aabs}[1]{\left\lVert#1\right\rVert}

\newcommand{\nc}{{N_\mathrm{c}}}
\newcommand{\rt}{{\mathbf{r}}}
\newcommand{\aem}{\alpha_{\mathrm{em}}}

\definecolor{lcolor}{rgb}{0.5,0,0}
\definecolor{citcolor}{rgb}{0,0.3,0.0}
\usepackage[breaklinks,colorlinks,urlcolor=blue!70!black,citecolor=citcolor,linkcolor=lcolor]{hyperref}

\begin{document}
\allowdisplaybreaks


\author{
\name{H. Hänninen\textsuperscript{a}\thanks{CONTACT H. Hänninen. Email: \email{henri.j.hanninen@gmail.com}}, J. Ilmavirta\textsuperscript{a}, and A. Kykkänen\textsuperscript{b}}
\affil{\textsuperscript{a}Department of Mathematics and Statistics, University of Jyväskylä,
 P.O. Box 35, 40014 University of Jyv\"askyl\"a, Finland;
 \\
 \textsuperscript{b}Department of Computational Applied Mathematics and Operations Research, Rice University, Houston TX, USA}
}

\title{Invertibility of the dipole-cross section transform for asymptotically large massless dipole states}

\maketitle

\begin{abstract}
We prove the injectivity of a two-parameter family of integral transforms arising from the problem of reconstructing the dipole amplitude of the proton from electron--proton scattering measurements. The proof is based on properties of the Laplace transform and asymptotics of Bessel functions. This is a step towards introducing qualitatively more general techniques as well as mathematical precision and rigor to the methods of inference in the search for gluon saturation effects in the future Electron--Ion Collider.
\end{abstract}

\begin{keywords}
integral transform; inverse problem; quantum chromodynamics; structure of the proton; deep inelastic scattering \\
\\
2020 \textit{Mathematics Subject Classification}. Primary 45Q05; secondary 44A15, 81V05, 81U40, 33C10.
\end{keywords}












\section{Introduction}
\label{sec:intro}

No one has seen inside the proton, which is known to be a composite particle about $1.68$ femtometers in diameter~\cite{10.1093/ptep/ptac097}.
The internal elementary particle structure is non-trivial, and its details have only been inferred indirectly by fitting model ansätze to data. Significant open questions about this structure remain and a new Electron--Ion Collider (EIC)~\cite{Accardi:2012qut:EIC,AbdulKhalek:2021gbh:EIC} experiment is being constructed with the aim of high-precision measurement of the composite structure.
We build upon the mathematical theory of inverse problems and the perspective of~\cite{Hanninen:2025iuv} to prove in some sense that measurements do indeed --- at least in principle --- determine some aspects of the interior structure uniquely.


Physically, the task is to recover the renormalized dipole amplitude $\tilde N(r,x)$ from the reduced cross section $\sigma_r(x,Q^2)$.
The details are laid out in Section~\ref{sec:dipole_picture}; the mathematical notation of our theorems will be self-contained and independent of the physical section.

The cross section is obtained from the dipole amplitude by the integral transform~\eqref{eq:full-ip-physical-lo-with-mass}, so the task is to invert this integral transform.
There is a separate integral transform for each value of the so-called Bjorken-$x$ parameter and these transforms are, unfortunately, very complicated and nigh intractable, so we simplify them.
The most crucial simplification is setting the masses of the quarks to zero, known as the zero-mass approximation \cite{Nadolsky:2009ge}.
This makes the double integral in \eqref{eq:full-ip-physical-lo} independent of the quark flavor, and the number and individual charges of the quarks can simply be absorbed into a prefactor.


We write $q\coloneqq Q$ and $p\coloneqq\sqrt{xs}$ and $f(r)\coloneqq\tilde N(r,x)$ for convenience.
From~\eqref{eq:full-ip-physical-lo} we get
\begin{equation}\label{eq:data}
\sigma_r(x,q^2)=Cq^3(\dip_pf)(q),
\end{equation}
with the integral transform $\dip_p$ defined in~\eqref{eq:full} below and some constant $C>0$.
The mathematical task is thus to invert the integral transforms $\dip_p$ for all $p>0$, which is a simplification of the task of inverting the original full integral transform in~\eqref{eq:full-ip-physical-lo-with-mass}.

This article is structured as follows: in Sections \ref{sec:intro-full-transform}, \ref{sec:intro-injectivity-trunc}, and \ref{sec:intro-main-theorem} we overview the key mathematical definitions and results and give an instructive simplified proof sketch that illustrates the main theorem in the leading truncation. In Section \ref{sec:dipole_picture} we provide background and motivation of the physical process and inference problem to be solved, and in Section \ref{sec:main_results} we prove the main theorem in detail. Section \ref{sec:outlook} gives a summary of the results and discusses the novel opportunities in high-energy physics enabled by the framework of inverse problems.

\subsection{The full transform} \label{sec:intro-full-transform}

For $p>0$ and $q>0$, the full dipole transform is defined by
\begin{equation}\label{eq:full}
(\dip_pf)(q)\coloneqq\int_0^1\int_0^\infty
 q\,r\,w(z)^2H(p,q,r,z)
 f(r)\,\der r\,\der z
\end{equation}
with the integral kernel
\begin{equation}
H(p,q,r,z)=\theta_p(q)w(z)^2\besk_0^2(w(z)qr)+(1-2w(z)^2)\besk_1^2(w(z)qr),
\end{equation}
where $\besk_\nu$ denotes the modified Bessel function of the second kind and $w(z) = \sqrt{z(1-z)}$. The weight $\theta_p$ is
\begin{equation}
\theta_p(q)=8\frac{1-q^2/p^2}{1+(1-q^2/p^2)^2}
\end{equation}

Proposition~\ref{prop:full-domain} shows that for $f\in L^1_c([0,\infty),r^{-1}\,\der r)$ the double integral in~\eqref{eq:full} converges absolutely, so the order of integration does not matter.

The integral operator $\dip_p$ and its truncated versions $\dip_{p,k}$ below are linear.
Therefore injectivity is the same as showing that the zero function is the only one in the kernel.

\subsection{Injectivity of the leading truncation} \label{sec:intro-injectivity-trunc}

Our approach is best explained through the example of the leading-order case.
The proof we give is a sketch; this is a special case of the more general Theorem~\ref{thm:finite} which is proven in full in Section~\ref{sec:finite}.
The leading-order truncation $\dip_{p,1}$ is obtained from the formula above by putting $\besk_0^2(x) = \besk_1^2(x) = \frac{\pi}{2x}e^{-2x}$, which is the leading asymptotic behavior as $x\to\infty$.
We write $L^1_c$ for the space of compactly supported integrable functions.

\begin{theorem}
\label{thm:leading}
Let $p>0$. If $f_1,f_2\in L^1_c([0,\infty),\der r)$ and
$\dip_{p,1}f_1(q)=\dip_{p,1}f_2(q)$ for every $q\in(0,\varepsilon)$ for some
$\varepsilon>0$, then $f_1=f_2$ almost everywhere.
\end{theorem}

\begin{proof}[Proof sketch]
Denote $f=f_1-f_2$ and let $F=2\pi^{-1}\dip_{p,1}f$.
The leading-order replacement turns the $r$-integral into a Laplace transform:
\begin{equation}
F(q)
=
\int_0^1
W_{p,0}(q,w(z))
(\Laplace f)(2w(z)q)
\,\der z,
\end{equation}
with an explicit weight function $W_{p,0}$ given in Remark~\ref{rem:leading}.
The right-hand side extends continuously to $q=0$, and the vanishing of $F$ on $(0,\varepsilon)$ gives
\begin{equation}
0
=
F(0)
=
(\Laplace f)(0)
\int_0^1
W_{p,0}(0,w(z))
\,\der z
.
\end{equation}
The integral does not vanish, so $(\Laplace f)(0)=0$.
For higher derivatives $F^{(N)}(0)$ we get a similar formula, and we can inductively find that all derivatives of $\Laplace f$ vanish at $0$.
Up to sign, these derivatives are the moments $\int_0^\infty r^Nf(r)\,\der r$ with $N\ge0$.
A function with compact support is determined by its moments, so $f=0$.
\end{proof}

Details on what the weight function is and why the integrals do not vanish are important, and establishing those features will take up a substantial part of the proof.
This proof sketch also explains why it will be convenient to redefine the integral transform in terms of the Laplace transform.

One may heuristically understand the end of the proof sketch so that the Laplace transform is analytic and so its vanishing Taylor series at a point makes it vanish. This is very similar to the way the light ray transform can be inverted in a product spacetime; see~\cite{FIO:lrt,FIKO:t-dep-wave}.
This analyticity follows from compact support and the Paley--Wiener theorem.

\subsection{Main theorem} \label{sec:intro-main-theorem}

The truncated transform $\dip_{p,m}$ is obtained from $\dip_p$ by expanding the squared Bessel functions near infinity and only keeping the $m$ leading terms; see Definition~\ref{def:truncations}.
The function space $\Mspace_m$ is defined in Section~\ref{sec:function-spaces}.
It consists of compactly supported functions that are integrable with respect to $r^{1-m}\,\der r$, plus distributions with compact support in $(0,\infty)$, subject to the inverse moment conditions $\int_0^\infty r^{-j}f(r)\,\der r=0$ for $1\le j\le m-1$.
For $m=1$ there are no moment conditions.

No moment condition is needed for the untruncated transform $\dip_p$ to be well defined.
The first inverse moment $\int_0^\infty r^{-1}f(r)\,\der r$ is the coefficient of a singularity $1/q$ at $q=0$, so it vanishes exactly when $\dip_pf$ stays bounded as $q\to0$. 

\begin{theorem}\label{thm:finite}
Let $p,\varepsilon > 0$, let $m \geq 1$ be an integer. The transform $\dip_{p,m}f(q)$ for $f \in \Mspace_m$ is well-defined at every $q > 0$. If $f_1,f_2 \in \Mspace_m$ and $\dip_{p,m}f_1(q) = \dip_{p,m}f_2(q)$ for all $q \in (0,\varepsilon)$, then $f_1 = f_2$.
\end{theorem}

\begin{remark}
The interval $(0,\varepsilon)$ can be replaced with any open interval $(\alpha,\beta)$ of positive real numbers.
The integral transform is holomorphic in a neighborhood of the real axis, and vanishing to all orders at $q=0$ follows.
Holomorphicity follows from essentially the same estimates that we give in the proofs below (cf. Lemma~\ref{lem:series} below), but for simplicity we restrict our proof to the case stated above.
\end{remark}

Any truncation order $m$ works, but letting $m\to\infty$ does not work, for two important reasons:
\begin{enumerate}
    \item The added terms in the expansion are not small, so they cannot be treated as a small perturbation to be handled by the Neumann series.
    \item If $f$ vanishes outside an interval $[a,b]$ with $0<a<b<\infty$ and satisfies the moment condition~\eqref{eq:moments} for all $j\ge1$, then $f=0$.
    Indeed, the substitution $t=1/r$ shows that all polynomial moments of $t\mapsto t^{-1}f(1/t)$ on $[1/b,1/a]$ vanish, and the Weierstrass approximation theorem gives $f=0$.
    This is not true if the support of $f$ is allowed to extend to zero.
\end{enumerate}


\section{Physical background: deep inelastic scattering in the dipole picture}
\label{sec:dipole_picture}

In this section we outline, without assuming prior knowledge of high-energy physics, how the data are measured, and how the dipole picture of deep inelastic scattering gives rise to the integral transform introduced in Section~\ref{sec:intro}. Readers interested only in the mathematical results may proceed directly to Section~\ref{sec:main_results}.
For the basics of particle physics, we refer the reader to~\cite{Griffiths1987}.

\subsection{The measured cross section}

In an electron--proton collider experiment, beams of electrons and protons are brought to collide in order to learn about the internal quark and gluon structure of the proton.
The electron, unlike the proton, is a point-like elementary particle whose interactions are described with exceptional precision by quantum electrodynamics (QED).
This makes the electron a clean probe: everything that is unknown about the collision is on the side of the proton.
When the momentum exchanged in the collision is large, the proton breaks apart and the scattering becomes sensitive to its quarks and gluons, a regime known as deep inelastic scattering (DIS).
The data relevant to this work were measured at the HERA collider at DESY in 1992--2007, at the center-of-mass energy of $318$\,GeV~\cite{Abramowicz:2015mha}.\footnote{We use the natural units $\hbar = c = 1$ standard in high-energy physics, in which energies and momenta are measured in gigaelectronvolts (GeV), and lengths in inverse GeV: $1\,\mathrm{GeV}^{-1} \approx 0.197 \times 10^{-15}$\,m. For comparison, the radius of the proton is approximately $0.84\times 10^{-15}\,\mathrm{m} \approx 4.3\,\mathrm{GeV}^{-1}$.}

Particle scattering is inherently random, and the theory predicts only the probabilities of the outcomes of a collision. 
The measured quantity is therefore a cross section, which is proportional to the probability of scattering. The colliding beams prepared by the accelerator experiment deliver $\mathcal{L}$ potential collisions per unit area within the detector, and the cross section $\sigma$ is the effective area of the target: then the expected number of scattering events is $\sigma \mathcal{L}$. The cross section is theoretically related to the non-trivial structure of the target via the interaction of the probe with the target. Since the experimental $\mathcal{L}$ is known, the cross section $\sigma$ can be measured for various scattering processes.

The QED interaction between the electron and the proton happens by exchanging a photon.
This photon is virtual, meaning that its energy $E$ and momentum $p$ do not satisfy the classical relativistic relation $E^2-\abs{p}^2=0$. 
For kinematics in particle physics, see e.g.~\cite[Section 3]{Griffiths1987}.
Quantum physics allows for the short-term existence of such a classically forbidden particle.
The virtuality of the photon is the deviation of $E^2-\abs{p}^2$ from the classically expected zero.

The experimentally controlled variables are the virtuality $Q^2 \geq 0$, the Bjorken variable $x \in (0,1)$, and the inelasticity $y \in (0,1)$, which satisfy $Q^2 = s x y$ when the masses of the particles are neglected.\footnote{Denoting by $k$, $k'$ and $p$ the four-momenta of the incoming electron, the scattered electron and the proton, and $q := k - k'$, these are defined as $Q^2 := -q^2$, $x := Q^2/(2 p\cdot q)$, $y := (p\cdot q)/(p\cdot k)$, and $s := (k+p)^2$, with Minkowski inner products of signature $(+,-,-,-)$.} Roughly speaking, $Q^2$ sets the resolution of the probe, which resolves structures of transverse size $\sim 1/Q$ within the proton; small $x$ corresponds to a high collision energy relative to the resolution scale, which is the regime where gluons dominate the structure of the proton; and $y$ is the fraction of the energy of the electron transferred to the proton in the rest frame of the proton. Since $y < 1$, at a fixed $x$ only the virtualities $Q^2 < x s$ are kinematically accessible: the data at a fixed $x$ lie on a bounded interval of $Q^2$, which shrinks as $x$ decreases.

In this kinematic region the electron interacts with the proton by emitting a virtual photon,\footnote{At virtualities $Q^2 \sim 10^4\,\mathrm{GeV}^2$ the electron can also interact via the weak interaction, but these contributions are negligible in the kinematic region of the dipole picture, $Q^2 \lesssim 10^2\,\mathrm{GeV}^2$.} and this emission is fully computable in QED. Dividing this known factor out of the measured cross section defines the \emph{reduced cross section}\footnote{The word ``reduced'' means that it measures the deviation from the interaction of point particles. In pure QED (no strong or weak nuclear forces) the reduced cross section is $\sigma_r(x, Q^2) = \delta(1 - x)$. That is, it contains no other information than forcing $x=1$.} $\sigma_r$~\cite{Abramowicz:2015mha}:
\begin{equation}
    \frac{\mathrm{d}^2\sigma}{\mathrm{d}x\, \mathrm{d}Q^2}
    = \frac{2\pi \alpha_{\mathrm{em}}^2}{x Q^4} \left[1 + (1-y)^2\right] \sigma_r(x, Q^2, y),
\end{equation}
where $\alpha_{\mathrm{em}} \approx 1/137$ is the fine structure constant.
The reduced cross section $\sigma_r$ is the combination
\begin{equation}
    \sigma_r(x, Q^2, y) = F_2(x, Q^2) - \frac{y^2}{1 + (1-y)^2} F_L(x, Q^2)
\end{equation}
of two structure functions of the proton, $F_2$ and $F_L$, which are, up to normalization, the total cross section of the virtual photon scattering off the proton, and the part of it due to longitudinally polarized photons, respectively.
From the perspective of inverse problems, the data are thus a finite set of noisy samples of the smooth function $\sigma_r$ on a bounded region of the kinematic variables, with uncertainties at the percent level in the most precisely measured regions~\cite{Abramowicz:2015mha}.

\subsection{The dipole picture of deep inelastic scattering}

\begin{figure}
    \centering
    \includegraphics[width=0.65\linewidth]{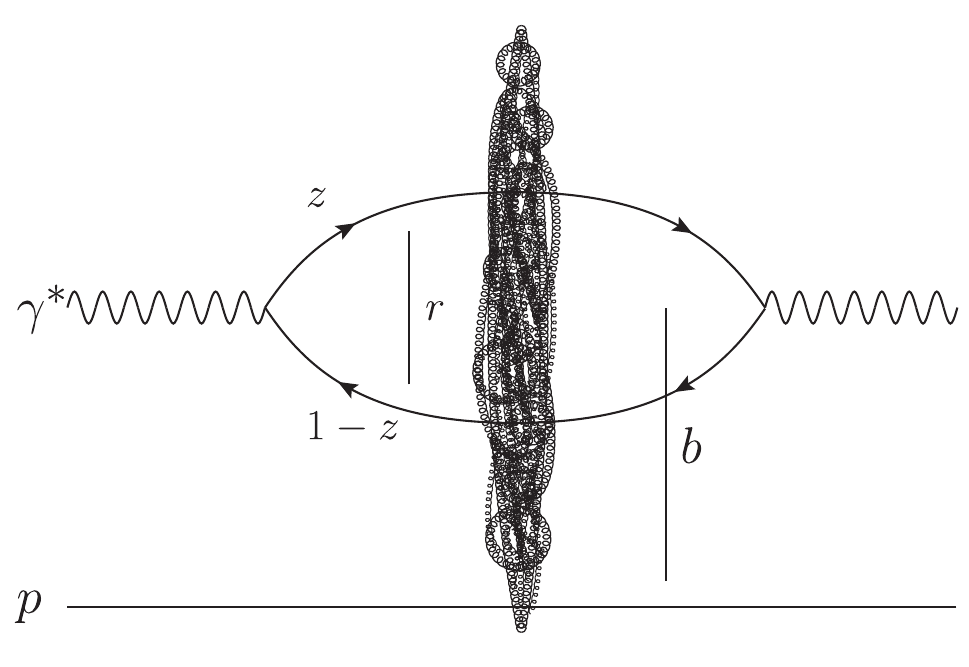}
    \caption{Illustration of the dipole picture of the virtual photon $\gamma^*$ deep inelastic scattering off the proton $p$~\cite{Hanninen:2021byo}. In the high gluon density limit of the scattering, the probe sees the target as filled by low momentum gluons denoted by the coiled lines. The probe photon fluctuates into a quark--antiquark quantum state, which scatters off the gluon cloud via the strong nuclear interaction. Key quantities are the spatial size of the dipole $r$, fractions of the probe momentum carried by the quark $z$ and anti-quark $1-z$, and the impact parameter $b$ which is the transverse separation of the probe from the center of the target. Horizontal axis of the illustration is time, which proceeds left to right, and vertical axis is transverse separation of the probe and target with respect to the collision axis. This diagram follows the light-cone perturbation theory rules~\cite{Brodsky:1997de}, which are analogous to those of Feynman diagrams, but arise in the high-energy limit of QCD in the color glass condensate effective field theory~\cite{Gelis:2010nm}.
    }
    \label{fig:dipole_picture}
\end{figure}

The virtual photon is a short-lived intermediate state of the electromagnetic field, which, unlike real light, has a longitudinal polarization state in addition to the two transverse ones. It carries no color charge --- the charge of the strong interaction --- and therefore cannot interact directly with the gluons of the proton. Quantum mechanically, however, it can fluctuate into a quark--antiquark pair with opposite color charges, which forms a color-neutral \emph{color dipole} characterized by the separation $r$ of the quark and the antiquark transverse to the collision axis, and by the fraction $z$ of the momentum of the photon carried by the quark. At small $x$, viewed in the rest frame of the proton, this fluctuation lives much longer than it takes to cross the proton --- at $x = 10^{-3}$ it extends over about a hundred proton radii~\cite{Kovchegov:2012mbw} --- so that the size of the dipole is frozen during the scattering. The scattering then factorizes into two independent steps~\cite{Nikolaev:1990ja,Mueller:1993rr}, illustrated in Fig.~\ref{fig:dipole_picture}: the splitting of the photon into a dipole with a given $(r, z)$, which is described by the light-cone wave functions of the photon computable in perturbation theory, and the scattering of a dipole of a fixed size $r$ off the color field of the proton, which cannot be computed from first principles and is described by the unknown dipole amplitude $N(r, x)$, averaged over the transverse position of the dipole relative to the proton.

The qualitative behavior of the dipole amplitude is nevertheless well understood. A very small dipole appears color neutral to the color field of the proton and passes through it almost unaffected, so that $N(r, x)$ vanishes, roughly as $r^2$, when $r \to 0$, which is known as color transparency. A large dipole, on the other hand, scatters with a probability approaching its maximal value, so that $N(r, x)$ levels off at large $r$: the proton appears to it as a black disk. The transition between these regimes takes place at $r \sim 1/Q_s(x)$, where the saturation scale $Q_s(x)$ grows as $x$ decreases, reflecting the growing gluon density of the proton; the dipole amplitude thus encodes the physics of gluon saturation~\cite{Iancu:2003xm,Gelis:2010nm}.
The strong interaction has finite range, and the target has a finite size, so for very large $r$ the amplitude $N(r,x)$ is expected to vanish. However, the precise behavior of dipole amplitude is an active question~\cite{Mantysaari:2024zxq} which is also a part of the motivation for the construction of this approach.

These features are important for the formulation of our mathematical inverse problem.
Our dipole amplitudes are compactly supported, which is assumed in our theorems.
Even if they were not compactly supported, the results remain applicable if any two candidate amplitudes agree after some level, e.g. due to saturating to the same value.
The operator $\dip_p$ is linear, so it suffices to apply it to the difference of two dipole models.

Combining the two steps, the cross section of the virtual photon is a superposition over all dipole configurations: the probability that the photon fluctuates into a dipole of size $r$ and momentum fraction $z$, multiplied by the probability that such a dipole scatters off the proton, and integrated over $r$ and $z$. Since the photon wave functions are known explicitly in terms of the modified Bessel functions $K_0$ and $K_1$, this superposition defines a linear integral transform that maps the dipole amplitude to the reduced cross section --- the dipole--cross section transform. We now derive this transform explicitly, following~\cite{Hanninen:2025iuv}; Appendix \ref{append:phys} briefly motivates why such a transform might be expected to exist.

\subsection{Derivation of the transform}
\label{sec:physics-and-derivation}

    We begin from the integral transform formulation of the dipole amplitude inference problem from~\cite{Hanninen:2025iuv}:
    \begin{equation}
        \label{eq:dip-int-orig}
        \sigma_r(x,Q^2)
        = 
            \int_{0}^{\infty} \!\!
            Z(r,Q^2,y)
            \tilde N(r,x)
            \der r
            ,
    \end{equation}
    where the normalization $\frac{\sigma_0}{2}$ is absorbed in the definition of the dipole amplitude $\tilde N \coloneqq \frac{\sigma_0}{2} N$, and the kernel is
    \begin{align}
        Z(r,Q^2,y) & \coloneqq r \Big[
                Z_{T}(r,Q^2) + \frac{2(1-y)}{1+(1-y)^2} Z_{L}(r,Q^2)
            \Big]
            \qquad\text{with}
            \\
        \mathcal{Z}_{T,L}(r,Q^2) & \coloneqq \frac{Q^2}{4 \pi \aem} \sum_f \int_0^1
            \abs{\psi^{\gamma^* \to q_f \bar q_f}_{T,L}(r, Q^2, z, f)}^2 \der z,
        \\
        \abs{\psi^{\gamma^* \to q_f \bar q_f}_T(\rt, Q^2, z)}^2 & \coloneqq \frac{2 \nc \alpha_{\mathrm{em}} e_f^2}{\pi}
        \Big( m_f^2 \besk_0^2(\varepsilon_f r) 
        \label{eq:phot-split-wavef1}
        + \big[z^2 + (1- z)^2\big] \varepsilon_f^2 \besk_1^2(\varepsilon_f r) \Big), 
        \\
        \abs{\psi^{\gamma^* \to q_f \bar q_f}_L(\rt, Q^2, z)}^2 
        & \coloneqq
        \frac{8 \nc \alpha_{\mathrm{em}} e_f^2}{\pi}
        Q^2 z^2 (1-z)^2 \besk_0^2(\varepsilon_f r), \label{eq:phot-split-wavef2}
    \end{align}
    where $\varepsilon^2_f = z(1-z)Q^2 + m_f^2$, $y = y(Q^2,x,s)\coloneqq \frac{Q^2}{xs}$, and $\besk_\nu$ are the modified Bessel functions of the second kind, $\nc = 3$ is the number of colors in QCD, and $e_f$ are the fractional charges of the quarks \cite{10.1093/ptep/ptac097}, i.e. the sum over $e_f^2$ is just a rational number which depends on which quarks are included in the problem.
    Therefore~\eqref{eq:dip-int-orig} can be spelled out as
    \begin{equation}
    \begin{split}
        \sigma_r(x,Q^2) =
        \frac{\nc}{2 \pi^2} Q^2 & \sum_f e_f^2 
        \int_{0}^{\infty} \int_0^1 
            \Bigg \lbrace
            8 \frac{(1-y(Q^2))}{1+(1-y(Q^2))^2}
            Q^2 z^2 (1-z)^2 \besk_0^2(\varepsilon_f r)
        \\
        &+
        \Big( \big[z^2 + (1-z)^2\big] \varepsilon_f^2 \besk_1^2(\varepsilon_f r) + m_f^2 \besk_0^2(\varepsilon_f r) \Big)
        \Bigg \rbrace
        \tilde N(r,x) \der z r \der r.
        \label{eq:full-ip-physical-lo-with-mass}
    \end{split}
    \end{equation}
    Equation \eqref{eq:full-ip-physical-lo-with-mass} is the original leading-order accuracy inference problem considered in~\cite{Hanninen:2025iuv} written into an explicit inverse problem from which the task is to solve the dipole amplitude $\tilde N$ as an unknown function.
    
    Lastly, we take the zero-mass approximation, i.e. set all quark masses to zero: $m_f \to 0 ~ \forall \, f \in \lbrace d,u,s,c,b,t \rbrace$, which yields
    \begin{equation}
    \begin{split}
        Q^{-2} \sigma_r(x,Q^2) =
        C
        \int_{0}^{\infty} \int_0^1 
            & \Bigg \lbrace
            8 Q^2 \frac{(1-y(Q^2))}{1+(1-y(Q^2))^2}
            w(z)^4 \besk_0^2\big(w(z) Q r\big)
        \\
        &+
        Q^2 \big[1 - 2 w(z)^2\big] w(z)^2 \besk_1^2 \big(w(z) Q r\big)
        \Bigg \rbrace
        r \tilde N(r,x) \der z \der r,
        \label{eq:full-ip-physical-lo}
    \end{split}
    \end{equation}
    where we defined $w(z) \coloneqq \sqrt{z(1-z)}$ and the constant $C \coloneqq \frac{\nc}{2 \pi^2} \sum_f e_f^2$. With these \eqref{eq:full-ip-physical-lo} is now in the form of \eqref{eq:full}, on which we focus in this work.

\section{Proof of Theorem~\ref{thm:finite}}
\label{sec:finite}
\label{sec:main_results}

In this section we prove Theorem~\ref{thm:finite}.
After fixing the function spaces in Section~\ref{sec:function-spaces}, we discuss the full transform in Section~\ref{sec:full} and define the truncated transforms in Section~\ref{sec:truncations}.
The inverse moment conditions give zeros at $s=0$ for the Laplace transforms in \eqref{eq:transform}, and these zeros cancel the powers of $w(z)q$ in the denominators.
The resulting series, derived in Section~\ref{sec:moment-expansion}, again gives a recursion, now for the moments of $f$.
Its coefficients are positive in a suitable sense by Section~\ref{sec:positivity}, and the proof is completed in Section~\ref{sec:proof}.

\subsection{Function spaces}
\label{sec:function-spaces}

For an integer $n\ge0$ we write $L^1_c([0,\infty),r^{-n}\,\der r)$ for the space of real-valued functions $f$ on $(0,\infty)$ with
\begin{equation}
\int_0^\infty r^{-n}\abs{f(r)}\,\der r<\infty
\end{equation}
that vanish almost everywhere outside a bounded interval.
The essential support may contain $0$.
We write $\mathcal E'((0,\infty))$ for the space of distributions with compact support in $(0,\infty)$.

Let $f_1\in L^1_c([0,\infty),r^{-n}\,\der r)$ and $f_2\in\mathcal E'((0,\infty))$.
Then $f=f_1+f_2$ is a distribution on $(0,\infty)$.
It can be integrated against every smooth function $\varphi$ on $(0,\infty)$ for which $r^n\varphi(r)$ is bounded on $(0,1]$. We set
\begin{equation}\label{eq:pairing}
\int_0^\infty\varphi(r)f(r)\,\der r
=
\int_0^\infty\varphi(r)f_1(r)\,\der r
+
\langle f_2,\varphi\rangle.
\end{equation}
The first integral converges absolutely, because $r^n\varphi(r)$ is bounded on $(0,b]$ for every $b>0$.
The right-hand side does not depend on the decomposition of $f$.
All integrals against such $f$ below are understood in the sense of~\eqref{eq:pairing}.

\begin{definition}\label{def:Mm}
For each integer $m\ge1$, let $\Mspace_m$ be the space of distributions $f=f_1+f_2$ on $(0,\infty)$ with $f_1\in L^1_c([0,\infty),r^{1-m}\,\der r)$ and $f_2\in\mathcal E'((0,\infty))$ satisfying
\begin{equation}\label{eq:moments}
\int_0^\infty r^{-j}f(r)\,\der r=0
\quad\text{for}\quad
1\le j\le m-1.
\end{equation}
For $m=1$ there is no condition~\eqref{eq:moments}.
\end{definition}

The inverse moment conditions play two roles.
For $3\le j\le m-1$, the condition~\eqref{eq:moments} cancels terms of order $w(z)^{1-j}$ in the integrands of~\eqref{eq:transform}.
These terms are not integrable at the endpoints of the $z$-interval.
The conditions with $j\in\{1,2\}$ are not needed for the $z$-integrals to converge.
Without them, $\dip_{p,m}f$ has terms of order $q^{-1}$ and $q^{-2}$ at $q=0$, and our proof uses them to remove these terms.
For the full transform, the condition with $j=1$ is exactly the condition for $\dip_pf$ to stay bounded as $q\to0$. 
We do not investigate which of the conditions are necessary for injectivity.

\subsection{The full transform}
\label{sec:full}

\begin{proposition}[A domain of the full transform]\label{prop:full-domain}
Let $p>0$ and $f\in L^1_c([0,\infty),r^{-1}\,\der r)$.
For every $q>0$, the double integral in~\eqref{eq:full} converges absolutely, so $\dip_pf$ is well-defined and the order of integration does not matter.
The function $\dip_pf$ is continuous on $(0,\infty)$.

The leading behavior when $q\to0$ is given by the estimate
\begin{equation}\label{eq:full-singular-part}
\sup_{q>0}\abs{(\dip_pf)(q)-\frac{2}{3q}\int_0^\infty r^{-1}f(r)\,\der r}\le C\aabs{f}_{L^1}
,
\end{equation}
which holds for some absolute constant $C$.
\end{proposition}

\begin{proof}
Choose $b>0$ such that $f=0$ almost everywhere on $(b,\infty)$.
Then $\aabs{f}_{L^1}\le b\aabs{r^{-1}f}_{L^1}$, which is finite.

The small-argument expansions \cite[\S10.31]{DLMF} give
\begin{equation}
\begin{split}
\besk_0(x)
&=
O(1+\abs{\log x})
\quad\text{and}
\\
\besk_1(x)
&=
x^{-1}+O\bigl(x(1+\abs{\log x})\bigr)
\end{split}
\end{equation}
as $x\to0$.
In particular,
\begin{equation}
 \besk_1^2(x)-x^{-2}
 =\bigl(\besk_1(x)-x^{-1}\bigr)\bigl(\besk_1(x)+x^{-1}\bigr)
 =O(1+\abs{\log x})
\end{equation}
as $x\to0$.
The large-argument expansion \cite[Eq.~10.40.2]{DLMF} gives $\besk_\nu(x)=O(x^{-1/2}e^{-x})$ as $x\to\infty$ for $\nu\in\{0,1\}$.
Therefore $x\besk_0^2(x)$ and $x\abs{\besk_1^2(x)-x^{-2}}$ tend to zero as $x\to0$ and stay bounded as $x\to\infty$.
Since the Bessel functions are continuous on $(0,\infty)$, there is an absolute constant $C_0>0$ such that
\begin{equation}
\begin{split}
x\besk_0^2(x)
&\le
C_0
\quad\text{and}
\\
x\abs{\besk_1^2(x)-x^{-2}}
&\le
C_0
\end{split}
\end{equation}
for all $x>0$.

Let $q>0$, $0<z<1$ and $r>0$, and set $x=w(z)qr$.
This is the argument of both $\besk_0$ and $\besk_1$ in~\eqref{eq:full}, and $q\,r\,w(z)^2=w(z)x$.
The bound $\abs{\theta_p(q)}\le4$ follows from
$2\abs{1-q^2/p^2}\le1+(1-q^2/p^2)^2$. Using also $0<w(z)\le1/2$ and $0\le1-2w(z)^2\le1$,
we obtain
\begin{equation}
\label{eq:full-k0-bound}
 \abs{q\,r\,w(z)^2\theta_p(q)w(z)^2\besk_0^2(x)f(r)}
 =\abs{\theta_p(q)}w(z)^3\,x\besk_0^2(x)\abs{f(r)}
 \le \frac{C_0}{2}\abs{f(r)}.
\end{equation}
The term involving $\besk_1^2$ in the integrand of \eqref{eq:full}
decomposes as
\begin{equation}\label{eq:full-k1-decomposition}
\begin{aligned}
 q\,r\,w(z)^2(1-2w(z)^2)\besk_1^2(x)f(r)
 ={}&(1-2w(z)^2)w(z)\,x\bigl(\besk_1^2(x)-x^{-2}\bigr)f(r)\\
 &+\frac{1-2w(z)^2}{q}\,r^{-1}f(r),
\end{aligned}
\end{equation}
and the first term on the right satisfies
\begin{equation}
\label{eq:full-k1-remainder-bound}
 \abs{(1-2w(z)^2)w(z)\,x\bigl(\besk_1^2(x)-x^{-2}\bigr)f(r)}
 \le \frac{C_0}{2}\abs{f(r)}.
\end{equation}
The last term in~\eqref{eq:full-k1-decomposition} is bounded by $q^{-1}r^{-1}\abs{f(r)}$.
All three terms are jointly measurable, and their bounds are integrable on $(0,1)\times(0,\infty)$.
Hence the double integral in~\eqref{eq:full} converges absolutely, and by Fubini's theorem the order of integration does not matter.

Since $\int_0^1(1-2w(z)^2)\,\der z=1-2\int_0^1z(1-z)\,\der z=\frac23$, the last term in~\eqref{eq:full-k1-decomposition} contributes
\begin{equation}
\frac{2}{3q}\int_0^\infty r^{-1}f(r)\,\der r
\end{equation}
to $(\dip_pf)(q)$.
The other two terms are bounded by $C_0\abs{f(r)}$ in total, so their contribution is bounded by $C_0\aabs{f}_{L^1}$.
This proves~\eqref{eq:full-singular-part} with $C=C_0$.

For fixed $z$ and $r$, these two terms are continuous in $q$, because $\theta_p$ and the Bessel functions are continuous.
The dominated convergence theorem with the $q$-independent majorant $C_0\abs{f(r)}$ shows that their contribution is continuous in $q$.
Hence $\dip_pf$ is continuous on $(0,\infty)$.
\end{proof}


\subsection{The truncated transforms}
\label{sec:truncations}

The Laplace transform of a function $v\in L^1_c([0,\infty),\der r)$ is
\begin{equation}
(\Laplace v)(s)=\int_0^\infty e^{-sr}v(r)\,\der r.
\end{equation}
If $v$ vanishes almost everywhere outside $[0,b]$, the integral converges absolutely for every $s\in\mathbb C$, since $\abs{e^{-sr}}\le e^{\abs{s}b}$ for $0\le r\le b$.
If $f_1\in L^1_c([0,\infty),r^{1-m}\,\der r)$ vanishes almost everywhere outside $[0,b]$, then
\begin{equation}\label{eq:inverse-weight-bound}
 \aabs{r^{-j}f_1}_{L^1}\le b^{m-1-j}\aabs{r^{1-m}f_1}_{L^1}
\end{equation}
for $0\le j\le m-1$, so $r^{-j}f_1\in L^1_c([0,\infty),\der r)$.
For $f\in\Mspace_m$, $0\le j\le m-1$ and $s\in\mathbb C$, we define
\begin{equation}
\bigl(\Laplace(r^{-j}f)\bigr)(s)=\int_0^\infty e^{-sr}r^{-j}f(r)\,\der r
\end{equation}
in the sense of~\eqref{eq:pairing}; the function $e^{-sr}r^{-j}$ is admissible there.

The truncated transforms are obtained by truncating the large-argument expansions of the squared Bessel functions in the kernel.
For each $\nu\in\{0,1\}$ and every integer $m\ge1$, the function $\besk_\nu^2$ has the expansion
\begin{equation}\label{eq:bessel-square-expansion}
\besk_\nu^2(x)
 =\frac{\pi}{2}e^{-2x}
 \left(\sum_{k=0}^{m-1}\beta_k^{(\nu)} x^{-k-1}
       +O(x^{-m-1})\right)
 \quad\text{as}\quad x\to+\infty,
\end{equation}
obtained by squaring the large-argument expansion of $\besk_\nu$ (see e.g.~\cite[Eqs.~10.40.2 and 10.17.1]{DLMF}).
The real numbers $\beta_k^{(\nu)}$ are the expansion coefficients.
Lemma~\ref{lem:bessel} recalls how they are computed and lists the properties we need.

We keep the first $m$ terms of the expansion of the square $\besk_\nu^2$.
This differs from squaring the first $m$ terms of the expansion of $\besk_\nu$.
That square reproduces $\beta_0^{(\nu)},\dots,\beta_{m-1}^{(\nu)}$, but it also contains terms of the orders $x^{-m-1},\dots,x^{-2m+1}$ whose coefficients are in general not $\beta^{(\nu)}_k$.
Truncation and squaring do not commute.

To identify a Laplace transform, start with the full transform \eqref{eq:full}. The arrow below indicates replacement of each $\besk_\nu^2(w(z)qr)$ by the first $m$ terms of \eqref{eq:bessel-square-expansion}. We have
\begin{equation}
\begin{aligned}
(\dip_pf)(q)
&=\int_0^1\int_0^\infty
 q\,r\,w(z)^2\bigl[\theta_p(q)w(z)^2\besk_0^2(w(z)qr)
 +(1-2w(z)^2)\besk_1^2(w(z)qr)\bigr]
 f(r)\,\der r\,\der z\\
&\xrightarrow{\text{truncate}}
 \frac{\pi}{2}\int_0^1\int_0^\infty
 \sum_{k=0}^{m-1}
 q\,r\,w(z)^2\bigl[\theta_p(q)w(z)^2\beta_k^{(0)}
       +(1-2w(z)^2)\beta_k^{(1)}\bigr]\\
&\hspace{6em}\times
 \frac{e^{-2w(z)qr}}{(w(z)qr)^{k+1}}f(r)\,\der r\,\der z\\
&=\frac{\pi}{2}\sum_{k=0}^{m-1}\int_0^1
 \frac{w(z)\bigl[\theta_p(q)w(z)^2\beta_k^{(0)}
       +(1-2w(z)^2)\beta_k^{(1)}\bigr]}{(w(z)q)^k}
 \left(\int_0^\infty e^{-2w(z)qr}r^{-k}f(r)\,\der r\right)\der z\\
&=\frac{\pi}{2}\sum_{k=0}^{m-1}\int_0^1
 \frac{W_{p,k}(q,w(z))}{(w(z)q)^k}
 \bigl(\Laplace(r^{-k}f)\bigr)(2w(z)q)\,\der z,
\end{aligned}
\end{equation}
where
\begin{equation}\label{eq:W}
W_{p,k}(q,w)
=
\bigl(\theta_p(q)w^2\beta_k^{(0)}
+(1-2w^2)\beta_k^{(1)}\bigr)
w.
\end{equation}
The $r$-integral is carried out first. For $k\ge3$ this order is forced, since for fixed $r$ the $z$-integral of $w(z)/(w(z)q)^k$ diverges.

\begin{definition}[Truncated transforms]\label{def:truncations}
For $p>0$ and an integer $m\ge1$, the truncated dipole transform
$\dip_{p,m}$ is defined on $\Mspace_m$ by
\begin{equation}\label{eq:transform}
 (\dip_{p,m}f)(q)
 =
 \frac{\pi}{2}\sum_{k=0}^{m-1}
 \int_0^1 W_{p,k}(q,w(z))
      \frac{\bigl(\Laplace(r^{-k}f)\bigr)(2w(z)q)}{(w(z)q)^k}\,\der z
\end{equation}
for $q>0$, with $W_{p,k}$ given by~\eqref{eq:W}.
\end{definition}

Lemma~\ref{lem:series} shows that the integrals in~\eqref{eq:transform} converge for $f\in\Mspace_m$.
Thus $\Mspace_m$ is a domain of $\dip_{p,m}$; we do not claim that it is the largest one.

\begin{remark}\label{rem:leading}
The transform in Definition~\ref{def:truncations} simplifies for $m = 1$.
By Lemma~\ref{lem:bessel}\ref{item:coeff3}, $\beta_0^{(0)}=\beta_0^{(1)}=1$, so the weight is
\begin{equation}
W_{p,0}(q,w)
=
\bigl(1+(\theta_p(q)-2)w^2\bigr)
w
=
\left(1+2\frac{-u^2+4u-1}{1+u^2}\,w^2\right)
w
,
\end{equation}
where $u=1-q^2/p^2$, and
\begin{equation}\label{eq:leading}
 (\dip_{p,1}f)(q)
 =
 \frac{\pi}{2}\int_0^1 W_{p,0}(q,w(z))
      (\Laplace f)(2w(z)q)\,\der z.
\end{equation}
This is the weight in the proof sketch of Theorem~\ref{thm:leading}.
Since $\theta_p(0)=4$, we have $W_{p,0}(0,w(z))=w(z)(1+2w(z)^2)>0$ for $0<z<1$, so the integral of the weight in the proof sketch in Section~\ref{sec:intro-injectivity-trunc} is indeed positive.
\end{remark}

\subsection{Moment expansion}
\label{sec:moment-expansion}

The Laplace transforms in~\eqref{eq:transform} can be expanded in terms of the moments of $f$.

\begin{lemma}\label{lem:laplace-moments}
Let $m\ge1$ and $0\le k\le m-1$ be integers, and let $f\in\Mspace_m$.
Then $\Laplace(r^{-k}f)$ is entire, and
\begin{equation}\label{eq:laplace-moments}
\bigl(\Laplace(r^{-k}f)\bigr)(s)
=
\sum_{N=0}^\infty
\frac{(-s)^{N+k}}{(N+k)!}
\int_0^\infty r^Nf(r)\,\der r
\end{equation}
for all $s\in\mathbb C$, with absolute convergence.
\end{lemma}

\begin{proof}
Write $f=f_1+f_2$ as in Definition~\ref{def:Mm}.
By~\eqref{eq:inverse-weight-bound}, $r^{-k}f_1$ is integrable with compact support, so $u_k\coloneqq r^{-k}f$ (extended to $\R$ by zero) is a compactly supported distribution.
By the Paley--Wiener theorem (see e.g.~\cite[Theorem~7.1.14]{Hormander}) its Laplace transform $\Laplace(r^{-k}f)(s)=\langle u_k,e^{-sr}\rangle$ is entire and we can write it as the convergent Taylor series
\begin{equation}
\Laplace(r^{-k}f)(s)
=
\sum_{n=0}^\infty
\frac{(-s)^n}{n!}
\int_0^\infty r^{n-k}f(r)\,\der r.
\end{equation}
For $0\le n\le k-1$ the integral vanishes by~\eqref{eq:moments}.
\end{proof}

\begin{lemma}\label{lem:series}
Let $p>0$, let $m\ge1$ be an integer, and let $f\in \Mspace_m$.
For every $q>0$, each integrand in \eqref{eq:transform}
extends continuously to $0\le z\le1$. Moreover,
\begin{equation}\label{eq:series}
\frac2\pi (\dip_{p,m}f)(q)
=
\sum_{N=0}^\infty (-q)^N\Psi_N(q)\int_0^\infty r^Nf(r)\,\der r,
\end{equation}
where
\begin{equation}\label{eq:Psi}
\Psi_N(q)
=
2^N\sum_{k=0}^{m-1}\frac{(-2)^k}{(N+k)!}
 \int_0^1 w(z)^N W_{p,k}(q,w(z))\,\der z .
\end{equation}
The series converges absolutely and uniformly on each bounded
interval in $[0,\infty)$, and its sum is the continuous extension of $2\pi^{-1}\dip_{p,m}f$ to $[0,\infty)$.
The series also converges locally uniformly on the complex disc $\abs{q}<2^{1/4}p$, and its sum is holomorphic there.
\end{lemma}

\begin{proof}
Let $0<z<1$ and $q>0$.
By Lemma~\ref{lem:laplace-moments} with $s=2w(z)q$,
\begin{equation}\label{eq:truncated-quotient-series}
\frac{\bigl(\Laplace(r^{-k}f)\bigr)(2w(z)q)}{(w(z)q)^k}
 =\sum_{N=0}^\infty(-q)^N\frac{2^N(-2)^k}{(N+k)!}\,w(z)^N
   \int_0^\infty r^Nf(r)\,\der r.
\end{equation}
Since the series in~\eqref{eq:laplace-moments} converges absolutely for every $s\in\mathbb C$,
the right-hand side is a power series in $w(z)q$ with infinite radius of convergence.
The quotient therefore extends continuously to $w(z)q=0$.
Since $W_{p,k}(q,w(z))$ is continuous in $z$, each integrand in~\eqref{eq:transform}
extends continuously to $0\le z\le1$.

Let $R>0$ and $0\le q\le R$.
The bound $\abs{\theta_p(q)}\le4$ from the proof of Proposition~\ref{prop:full-domain},
together with $0\le w(z)\le1/2$ and $0\le1-2w(z)^2\le1$, gives
\begin{equation}
 \abs{W_{p,k}(q,w(z))}
 \le w(z)\Bigl(\abs{\theta_p(q)}w(z)^2\abs{\beta_k^{(0)}}
      +(1-2w(z)^2)\abs{\beta_k^{(1)}}\Bigr)
 \le \abs{\beta_k^{(0)}}+\abs{\beta_k^{(1)}}.
\end{equation}
We also have $2^Nw(z)^Nq^N\le R^N$ and $1/(N+k)!\le1/N!$.
Hence the absolute value of the $N$th term on the right of~\eqref{eq:truncated-quotient-series},
multiplied by $W_{p,k}(q,w(z))$, is at most
\begin{equation}\label{eq:truncated-series-majorant}
 2^k\left(\abs{\beta_k^{(0)}}+\abs{\beta_k^{(1)}}\right)
 \frac{R^N}{N!}\abs{\int_0^\infty r^Nf(r)\,\der r}.
\end{equation}
This majorant is independent of $z$ and $q\in[0,R]$.
It is summable in $N$, because the series~\eqref{eq:laplace-moments} with $k=0$ and $s=R$
converges absolutely.
We may thus integrate~\eqref{eq:truncated-quotient-series} against $W_{p,k}$ term by term
in~\eqref{eq:transform}.
Collecting the terms with the same index $N$ gives~\eqref{eq:series} and~\eqref{eq:Psi}.
The same majorant gives absolute and uniform convergence for $0\le q\le R$.
Each term is continuous in $q$ because $\theta_p$ is, so the sum is continuous on $[0,R]$.

The function $\theta_p$ is holomorphic on the disc $\abs{q}<2^{1/4}p$,
since its poles satisfy $q^2=p^2(1\pm i)$.
On a closed disc $\abs{q}\le R<2^{1/4}p$, the same estimate holds with the additional factor
$\max\{1,\sup_{\abs{q}\le R}\abs{\theta_p(q)}/4\}$.
Each term is holomorphic in the open disc, so the locally uniform sum is holomorphic there.
\end{proof}

\subsection{Bessel coefficients and positivity}
\label{sec:positivity}

\begin{lemma}
\label{lem:bessel}
The expansion coefficients of the squared Bessel functions in~\eqref{eq:bessel-square-expansion} satisfy:
\begin{enumerate}[label=(\alph*)]
\item\label{item:coeff3}
$\beta^{(0)}_0=\beta^{(1)}_0=1$, $\beta^{(0)}_1=-\frac14$ and $\beta^{(1)}_1=\frac34$.
\item\label{item:coeff1}
$(-1)^k\beta^{(0)}_k>0$ for all $k\geq0$.
\item\label{item:coeff2}
$(-1)^k(\beta^{(0)}_k+\beta^{(1)}_k)>0$ for all $k\geq2$.
\end{enumerate}
\end{lemma}

\begin{proof}
The Bessel functions have the expansion
\begin{equation}
\besk_\nu(x)
\sim
\sqrt{\frac{\pi}{2x}}\,e^{-x}\sum_{k=0}^\infty \alpha_k^{(\nu)}x^{-k}
\end{equation}
\cite[Eqs.~10.40.2 and 10.17.1]{DLMF} with the coefficients
\begin{equation}
\label{eq:hankel-coeff}
\alpha_k^{(\nu)} = \frac{\prod_{j=1}^k \big(4\nu^2-(2j-1)^2\big)}{k!\,8^k}
\end{equation}
for $k\ge0$, interpreting the empty product so that $\alpha_0^{(\nu)}=1$.
Squaring leads to the expansion~\eqref{eq:bessel-square-expansion} for $\besk_\nu^2(x)$ with coefficients
\begin{equation}
\label{eq:beta-sum}
\beta^{(\nu)}_k = \sum_{i=0}^k \alpha_i^{(\nu)}\alpha_{k-i}^{(\nu)}.
\end{equation}
In particular, $\beta^{(\nu)}_0=(\alpha^{(\nu)}_0)^2=1$ and $\beta^{(\nu)}_1=2\alpha^{(\nu)}_1$.
Since $\alpha^{(0)}_1=-\frac18$ and $\alpha^{(1)}_1=\frac38$, claim~\ref{item:coeff3} follows.

For $\nu\in\{0,1\}$ we have the explicit formulas
\begin{equation}
\begin{split}
\alpha_k^{(0)}
&=
(-1)^k
\frac{\big((2k-1)!!\big)^2}{k!\,8^k}
\qquad\text{and}\\
\alpha_k^{(1)}
&=
-\frac{2k+1}{2k-1}\,\alpha_k^{(0)}
\end{split}
\end{equation}
for $k\ge0$, with the convention $(-1)!!=1$.
Consequently, $\alpha_i^{(0)}$ has the sign $(-1)^i$ for all $i\ge0$, and $\alpha_i^{(1)}$ has the sign $(-1)^{i+1}$ for all $i\ge1$.
In terms of absolute values we may write
\begin{equation}
(-1)^k\beta^{(0)}_k
=
\sum_{i=0}^k \abs{\alpha_i^{(0)}\alpha_{k-i}^{(0)}}
,
\end{equation}
and claim~\ref{item:coeff1} follows immediately.

For claim~\ref{item:coeff2} with $k=2$, we have $\alpha^{(0)}_2=\frac{9}{128}$ and $\alpha^{(1)}_2=-\frac{15}{128}$.
Thus $\beta^{(0)}_2=\frac5{32}$ and $\beta^{(1)}_2=-\frac3{32}$, and their sum is $\frac1{16}>0$.
For $k\geq3$ we separate the summands in~\eqref{eq:beta-sum} with $i\in\{0,1,k-1,k\}$.
For $1\le i\le k-1$ both products $\alpha_i^{(0)}\alpha_{k-i}^{(0)}$ and $\alpha_i^{(1)}\alpha_{k-i}^{(1)}$ have the sign $(-1)^k$.
Using also $\abs{\alpha_1^{(0)}}=\frac18$ and $\abs{\alpha_{k-1}^{(0)}}=\frac{8k}{(2k-1)^2}\abs{\alpha_k^{(0)}}$, we get
\begin{equation}
(-1)^k(\beta^{(0)}_k+\beta^{(1)}_k)
=
\tfrac{20k-12}{(2k-3)(2k-1)^2}
\abs{\alpha_{k}^{(0)}}
+
\sum_{i=2}^{k-2}
\left(
\abs{\alpha_i^{(0)}\alpha_{k-i}^{(0)}}
+
\abs{\alpha_i^{(1)}\alpha_{k-i}^{(1)}}
\right)
,
\end{equation}
which is indeed positive.
\end{proof}

\begin{lemma}\label{lem:positivity}
For every $p>0$ and all integers $m\ge1$ and $N\ge0$, the
coefficient $\Psi_N(0)$ in \eqref{eq:Psi} is positive.
\end{lemma}

\begin{proof}
For integers $n\ge0$ we use the fact that~\cite[Eq.~5.12.1]{DLMF}
\begin{equation}
B_n
\coloneqq
\int_0^1 w(z)^n\,\der z
=
\frac{\Gamma(\frac n2+1)^2}{\Gamma(n+2)}
.
\end{equation}
Using $\Gamma(t+1)=t\Gamma(t)$, we find
\begin{equation}
\frac{B_{n+2}}{B_n}
=\frac{(\frac n2+1)^2}{(n+3)(n+2)}
=\frac{n+2}{4(n+3)}.
\end{equation}
Since $\theta_p(0)=4$, we have $W_{p,k}(0,w(z))=w(z)\bigl(4w(z)^2\beta_k^{(0)}+(1-2w(z)^2)\beta_k^{(1)}\bigr)$.
Expanding this in~\eqref{eq:Psi} gives the following two integrals multiplying the Bessel coefficients:
\begin{equation}
\begin{aligned}
 \int_0^1 4w(z)^{N+3}\,\der z
 &=4B_{N+3}=\frac{N+3}{N+4}B_{N+1},\\
 \int_0^1 w(z)^{N+1}(1-2w(z)^2)\,\der z
 &=B_{N+1}-2B_{N+3}=\frac{N+5}{2(N+4)}B_{N+1} .
\end{aligned}
\end{equation}
Substituting these values into~\eqref{eq:Psi} gives
\begin{equation}
\Psi_N(0)=\frac{2^NB_{N+1}}{2(N+4)\,N!}
 \sum_{k=0}^{m-1}(-2)^k\frac{N!}{(N+k)!}
 \bigl[(N+5)\beta_k^{(1)}+2(N+3)\beta_k^{(0)}\bigr].
\end{equation}
The prefactor is positive, so it suffices to show that the sum is positive.
By Lemma~\ref{lem:bessel}\ref{item:coeff3}, the $k=0$ contribution to the sum is $3N+11$.
For $m=1$ this is the whole sum, which is thus positive.
Let now $m\ge2$.
By Lemma~\ref{lem:bessel}\ref{item:coeff3} again, the $k=1$ contribution is
\begin{equation}
\frac{2}{N+1}\left[-\frac34(N+5)+\frac12(N+3)\right]
=-\frac{N+9}{2(N+1)}\ge-\frac92.
\end{equation}
For $k\ge2$, the bracket multiplied by $(-1)^k$ equals
\begin{equation}
(N+5)(-1)^k(\beta_k^{(0)}+\beta_k^{(1)})
   +(N+1)(-1)^k\beta_k^{(0)},
\end{equation}
which is positive by Lemma~\ref{lem:bessel}\ref{item:coeff1} and~\ref{item:coeff2}.
Since $(-2)^k=(-1)^k2^k$, the $k$th contribution is positive.
The sum is thus at least $(3N+11)-\frac92=3N+\frac{13}2>0$.
\end{proof}

\subsection{Proof of the main theorem}
\label{sec:proof}

\begin{proof}[Proof of Theorem~\ref{thm:finite}]
Denote $f=f_1-f_2$, so that $\dip_{p,m}f(q)=0$ for $q\in(0,\varepsilon)$.

By Lemma~\ref{lem:series}, each integrand in \eqref{eq:transform}
is continuous on $[0,1]$ after extension to the endpoints.
Thus $\dip_{p,m}f(q)$ is well-defined for every $q>0$.

Let $F$ be the sum of the series~\eqref{eq:series} on the disc $\abs{q}<2^{1/4}p$.
By Lemma~\ref{lem:series}, $F$ is holomorphic there and coincides with $2\pi^{-1}\dip_{p,m}f$ on $(0,2^{1/4}p)$.
Let $\delta=\min\{\varepsilon,2^{1/4}p\}$.
The values of $\dip_{p,m}f$ on $(0,\delta)$ determine all derivatives of $F$ on $(0,\delta)$.
By continuity of these derivatives, they also determine $F^{(N)}(0)$ for every $N\ge0$.

Each term of~\eqref{eq:series} is holomorphic on the disc, and the series converges locally uniformly.
By the Weierstrass theorem, the Taylor coefficients of $F$ at zero are the sums of the Taylor coefficients of the terms.
The $n$th term vanishes to order $n$ at $q=0$, so only the terms with $n\le N$ contribute to the coefficient of $q^N$.
Separating the term with $n=N$ gives
\begin{equation}
 \frac{F^{(N)}(0)}{N!}
 = (-1)^N\Psi_N(0)\int_0^\infty r^Nf(r)\,\der r
   +\sum_{n=0}^{N-1}(-1)^n\frac{\Psi_n^{(N-n)}(0)}{(N-n)!}\int_0^\infty r^nf(r)\,\der r.
\end{equation}
Solving for the moment gives
\begin{equation}
\int_0^\infty r^Nf(r)\,\der r
=
\frac{(-1)^N}{\Psi_N(0)}
 \left(\frac{F^{(N)}(0)}{N!}
 -\sum_{n=0}^{N-1}(-1)^n\frac{\Psi_n^{(N-n)}(0)}{(N-n)!}\int_0^\infty r^nf(r)\,\der r\right).
\end{equation}
The sum is empty at $N=0$.
The denominator is positive by Lemma~\ref{lem:positivity}.
Hence the recursion recovers all moments $\int_0^\infty r^Nf(r)\,\der r$ with $N\ge0$ from the data.

It remains to show that these moments determine $f$.
By linearity, it suffices to show that $f\in\Mspace_m$ vanishes if all these moments vanish.
Write $f=f_1+f_2$ as in Definition~\ref{def:Mm}.
Let $u$ be the distribution on $\R$ obtained by extending $f_1$ and $f_2$ by zero to $\R$ and adding them.
Here $f_1$ is an integrable function with compact support by~\eqref{eq:inverse-weight-bound}, and $f_2$ is a distribution with compact support in $(0,\infty)$.
As in Section~\ref{sec:function-spaces}, $u$ does not depend on the decomposition.
Then $u$ has compact support, and
\begin{equation}
\langle u,r^N\rangle=\int_0^\infty r^Nf(r)\,\der r=0
\end{equation}
for all integers $N\ge0$.
By the Weierstrass approximation theorem, polynomials are dense in the space of smooth functions on $\R$ with its usual topology.
A distribution with compact support is continuous in this topology, so $u=0$.
Hence $f=0$.
For $f\in L^1_c([0,\infty),r^{1-m}\,\der r)$ this means that $f=0$ almost everywhere.
\end{proof}


\section{Discussion and outlook} \label{sec:outlook}

The problem of inferring the dipole amplitude from deep inelastic scattering cross section data has been the objective of a substantial amount of research in high-energy physics \cite{Golec-Biernat:1998zce,Lappi:2013zma,Ducloue:2019jmy,Beuf:2020dxl,Casuga:2023dcf,Casuga:2025etc}.
We began the construction of mathematical foundations of this indirect measurement problem and showed in Theorem~\ref{thm:finite} that the problem is uniquely solvable under some assumptions:
\begin{itemize}
    \item Any dipole amplitude vanishes for very large $r$.
    \item The masses of the quarks are negligibly small.
    \item The full model is replaced by an expansion of any finite order in a large scale limit.
\end{itemize}

In many inverse problems the solution is not unique: there are several underlying models that produce exactly the same measured data.
Proving that this is not the case for this problem --- even in a simplified model --- is of great value, for it implies that agreement with data is a sign of reliability.

The proof also comes with an inversion method, which is particularly transparent in the leading-order version in Theorem~\ref{thm:leading}.
That is, one does not need to parametrize a model for the dipole amplitude and then fit those parameters to data.
Instead, we can simply take the data and compute the dipole amplitude from it.
Whether the ill-posedness prevents us from actually implementing this inversion method on noisy data remains to be seen.

The study of the computational aspects of this inverse problem was initiated in~\cite{Hanninen:2025iuv} and a similar framing was developed for the parton distribution function inverse problem in \cite{Hanninen:2026cea}.
In order to develop a reliable and accurately modeled method, we hope to see contributions from the broad inverse problems community.
Improving our ability to accurately and reliably reconstruct the interior structure of the proton from deep inelastic scattering data becomes increasingly important with the advent of the new Electron--Ion Collider~\cite{Accardi:2012qut:EIC,AbdulKhalek:2021gbh:EIC}.

\subsection*{Acknowledgments}

HH and JI were supported by the Research Council of Finland (Flagship of Advanced Mathematics for Sensing, Imaging and Modelling grant 359208; Centre of Excellence of Inverse Modelling and Imaging grant 353092), and a Väisälä project grant by the Finnish Academy of Science and Letters.
JI was also supported by other RCF grants (351665, 351656, 358047, 360434).
AK was supported by the corporate members of the
GeoMathematical Imaging Group at Rice University.


\subsection*{Use of generative AI}
The authors produced the physical setting, the formulation of the mathematical inverse problem for all $m$, and the detailed proof of the case $m=1$.
Claude (Opus 5.5) and ChatGPT (GPT-6.2 Astra) were used to generate the general proof $m>1$ and for proofreading.
The authors have rewritten the proof in a human-friendly form and verified all proofs.

\appendix

\section{Trivialization to Laplace transform} \label{append:phys}

    For completeness we note that if one takes the approximation that each constituent of the quark--antiquark dipole carries the average momentum fraction $z \equiv \frac{1}{2}$, then in the large-$r$ limit the integral transform explicitly reduces to the Laplace integral transform, which we can invert explicitly. Under these assumptions the reduced cross section expression becomes
    \begin{equation}
    \begin{split}
    \sigma_r(Q,x)
    &=
    \frac{\nc}{2\pi} \Big( \sum_f e_f^2 \Big) \frac{Q^3}{2^3}
    \left( 1
    +
    4 \frac{1-\frac{Q^2}{s x}}{1+(1-\frac{Q^2}{s x})^2}
    \right)
    \int_{0}^{\infty}
    e^{-Qr}
    \tilde N(r,x) \der r
    \\
    &=
    \frac{\nc}{2\pi} \Big( \sum_f e_f^2 \Big) \frac{Q^3}{2^3}
    \left( 1
    +
    4 \frac{1-\frac{Q^2}{s x}}{1+(1-\frac{Q^2}{s x})^2}
    \right)
    \Laplace_r \tilde N(Q, x)
    \end{split}
    \end{equation}
    from which we can just solve the inverse transform:
    \begin{align}
        \tilde N(r,x) & =  \Laplace_Q^{-1} \left[ 
                    \frac{\sigma_r(Q,x)}{
                    \frac{\nc}{2\pi} \Big( \sum_f e_f^2 \Big) \frac{Q^3}{2^3}
                    \left( 1
                    +
                    4 \frac{1-\frac{Q^2}{s x}}{1+(1-\frac{Q^2}{s x})^2}
                    \right)
                    }
                    \right].
    \end{align}
    This shows that the integral operator under study in this work is concretely connected to an explicitly invertible integral transform as a limiting (non-physical) case. However, since our broader approach does not take this approximation, we merely make this point here as a qualitative motivation of the inverse problems approach towards the inversion of the integral transform defined by the physical theory \eqref{eq:full-ip-physical-lo}.



\printbibliography

\end{document}